# Student interest in introductory quantum mechanics: the role of intuition

Daphne Maniatis and Yangqiuting Li
*Department of Physics, Oregon State University, Corvallis, Oregon 97331, USA*

In this study, we investigated students’ interest in an introductory quantum mechanics (QM) course, with particular attention to the role of intuition in students’ interest in QM. We used a distinction proposed by Corsiglia et al. between aspects of QM that feel *counterintuitive* (meaning contrary to one’s intuition) and *unintuitive* (meaning one lacks intuition) to analyze interviews conducted with introductory QM students. We found that many students were interested in counterintuitive phenomena in QM, especially when they were connected to experiments or physical representations. We further found that when students felt that QM was unintuitive and struggled to connect QM content to a physical picture, they were often less interested. Connections to physical systems or applications appeared to help make abstract QM topics more physically meaningful and support students’ interest. Our findings can inform the design of introductory QM courses that foster student interest and support engagement and continued participation in QM-related fields.

# I. INTRODUCTION

Beginning to learn quantum mechanics (QM) is often an exciting and pivotal moment for students in undergraduate physics programs, but it also presents substantial learning challenges. Much literature in Physics Education Research (PER) has been dedicated to understanding students’ reasoning and conceptual difficulties in QM (e.g. [1,2]), finding that the abstractness of QM and the tendency of students to overgeneralize content learned in specific contexts often pose challenges for student understanding. Learning QM also presents specific epistemological challenges for students, including learning to use mathematical formalism not only for calculation, but also as a central resource for understanding quantum phenomena and developing quantum intuition [3].

One important epistemological challenge in QM concerns students’ experiences with intuition. Prior studies suggest that QM is often described as less intuitive than other physics courses [4–17], and building intuition can be an important instructional goal. Corsiglia et al. examined students’ experiences with intuition in an introductory QM class and what students understood intuition to mean [18]. They introduce a distinction between a subject feeling counterintuitive, where students encounter something that differs from what they would intuitively expect, and it feeling unintuitive, wherein students have few expectations to draw on. They found that students in a QM course more often described material as unintuitive than counterintuitive and that students’ self-reported sense of intuition was negatively correlated with their reported struggle. While students often face challenges with intuition in QM, there is evidence that developing QM intuition is both possible and useful [3]. Prior work also points to the need for instructors to address intuition explicitly in QM instruction [18,19].

Learning QM also comprises affective and motivational challenges. Johansson et al. found that students often come into their first QM class with strong interest in the subject and high expectations for cultivating a deep understanding of the world and taking important steps towards becoming a physicist [20,21]. They also found that these expectations were not often met, with classes leaning heavily on mathematics and eschewing most discussions of interpretation in favor of calculation. When there is a lack of opportunity to build deep conceptual understanding, students may lose interest in the subject, in some cases moving away from QM, or even physics, as a result.

These findings point to interest as an important dimension of students’ experiences in QM. Interest refers to a content-specific motivational state characterized by increased attention, concentration, and affect, which can develop into a lasting tendency to re-engage with particular content [22]. Interest has been shown to be an important predictor of student engagement, performance, and effort [22–37]. In physics, interest has also been shown to be closely associated with physics identity [38,39], which in turn is associated with students’ physics career choices [40]. Prior studies have shown that interest is not fixed but develops in stages over time, influenced by students’ interactions with their environment, instructors, and peers [41]. Prior studies have also examined students’ interest in QIST careers and quantum education programs [42–47], further showing that interest in quantum-related areas can be shaped by educational experiences. In QM specifically, studies found that students’ interest sometimes decreased when they felt there was a lack of opportunity to build deep conceptual understanding [20,21], while students’ interest may increase when instructors explicitly attend to matters of QM interpretation [48]. These studies suggest that instructional choices may support students’ interest by helping them navigate the epistemological challenges presented by QM.

Prior work further suggests that students’ epistemological and affective experiences in science learning are closely intertwined [49–51], which may be particularly salient in QM given its unique epistemological and affective challenges. Taken together, the literature above suggests that students’ interest in QM may be related to their opportunities to build conceptual and intuitive meaning of quantum ideas, and that instructional resources may play a role in supporting these opportunities. However, little is known about how students’ experiences of intuition, including experiences of QM as counterintuitive or unintuitive, relate to their interest in upper-division QM courses. To address this gap, we focus here on the relationship between students’ experiences of intuition and their interest in an introductory upper-division QM course. This study is part of a larger project that aims to understand the development and interrelation of students’ epistemological and motivational beliefs and experiences across an upper-division QM sequence. The present study is guided by the following research question: **What role does intuition play in students’ interest in QM?**

# II. METHODOLOGY

This study was conducted at a large public research university in the US. The student participants were enrolled in an introductory QM class taken mainly by third-year physics majors. The course is an intensive, 5-week course that meets for seven hours a week and focuses on active learning pedagogies such as group work and interactive simulations. The full QM sequence comprises four courses; this study focuses on the first course, which takes a spins-first approach to teaching undergraduate QM, emphasizing the exploration of the postulates of QM through the results of Stern-Gerlach spin measurements. Students first develop QM formalism through discrete spin systems and then extend those ideas to continuous Hilbert spaces through the infinite well potential.

A total of eight students ($N = 8$) participated in interviews for this study. Participants were recruited via in-class and online announcements. All eight students who signed up were interviewed and consented to participate in this study, and each received a $20 gift card for participating. All participant names used in this paper are pseudonyms. Of the eight students, three identified as men, four as women, and one as genderfluid, while all identified as White or Caucasian. Six of the eight students were physics majors, one was a physics minor, and one was not pursuing a degree in physics. This course is required for all physics majors and may count as an elective in related majors.

The interviews were conducted by the first author during the final two weeks of the course. The hour-long interviews were semi-structured and followed a protocol designed with a focus on students’ epistemological and motivational beliefs in QM. The interview included topics such as self-efficacy, interest, intuition, real-world connections of course material, and the role of math in learning QM. This paper focuses mainly on responses addressing interest and intuition. Examples of interview questions that directly probed these constructs included:

- How interested are you in QM?
- When did you first become interested in QM?
- Have you developed, or are you developing, intuition in QM? If so, how? If not, why not?

The interviews were recorded and the transcripts were cleaned by the first author. The first coding cycle followed an open coding approach [52] to identify emergent themes across the interviews. Both authors independently coded one of the transcripts and subsequently discussed their codebooks until agreement was reached on the preliminary codebook. The coding focused on students’ experiences of interest and intuition and the relation between them but also attended to related experiences they raised. Particular attention was paid to instances where students referenced content as either counterintuitive or unintuitive and to expressions of interest. Following the definition of interest given in the introduction, responses were coded as indicating interest not only when explicitly mentioned but also when students expressed positive affect with words such as “cool,” described engagement with class material, or expressed a desire to re-engage with or learn more about the material. See Table I for several representative codes as well as their definitions and relevant examples. These codes are non-exclusive, so a response can be given multiple codes. After the authors reached agreement about the codebook, the first author coded the rest of the transcripts. After all transcripts were coded, the first author engaged in a second round of coding to consolidate and identify prominent themes. Throughout the coding process, both authors met regularly to discuss the coding decisions and themes that emerged in the data.

TABLE I. Sample codes, definitions, and responses.

| Code | Definition | Example |
| --- | --- | --- |
| QM is counter-intuitive | Student expressed a moment when QM went against prior intuition or expectations | *“[The double slit experiment] goes against your intuitions because you can observe…an interference pattern”* |
| QM is unintuitive | Student expressed a moment when they lacked intuition or expectations about QM | *“I haven’t had a strong feeling that…an answer should be this and it’s, like, the opposite”* |
| Interest | Student expressed interest in QM explicitly, with (re-)engagement, or through affect (i.e., “cool”) | *“I… thought that it was really cool, and I wanted to learn more about it”* |

## III. RESULTS

### A. Students’ interest was sparked by counterintuitive QM ideas and phenomena

Our interviews suggest that counterintuitive phenomena, particularly those tied to experiments, often play an important role in sparking and developing QM interest among students. Prior work has shown that students enter QM classes having heard of wave-particle duality, the double slit experiment, or Schrödinger’s cat and are often excited to learn more about the subject [20,21], and we observed similar patterns of interest throughout our course as well.

For Justin, for example, a video he had seen prior to the course about the double slit experiment was particularly intriguing: “*you shoot one electron, and then it still makes waves…I thought it was, like, wow, it’s really interesting. I want to learn more about that.”* Justin described a similar reaction to the Stern-Gerlach experiment as he explained: “*When you're shooting a random particle in different spins, you get just two dots. I always think that's counterintuitive. Because you'd expect others*,” and he expressed that learning about this phenomenon made him want “*to continue to fully understand*” it. Both the double slit and Stern-Gerlach experiments were interesting to this student because the results did not match classical expectations, and Justin was inspired to learn more about QM as a result.

Similarly, Morgan, who had prior experience with the double slit experiment, explained that “*if you send…an electron through a double slit, you're gonna think classically it's just gonna scatter. But [it] goes against your intuition because you can observe an interference pattern.*” She further described this counterintuition as part of what made QM more interesting to her: “*I think it makes quantum all the better...And I think quantum's so fun because it kind of throws you sideways, and then you have to figure out how to orient yourself.*” Expanding on this idea, she explained that generally, when met with results that defied classical expectations, “*I want to learn more. Because I was wrong.”* For this student as well, the counterintuitive experimental results appeared to generate interest alongside a desire to resolve the discrepancy between the classical expectation and the quantum outcome.

For Jamie, it was spin-1 systems that were especially counterintuitive. She also described this kind of experience as a source of interest: “*I think especially running into something that doesn't make any sense is really intriguing. And then it feels really cool when you figure it out and you understand it, because it's weird. Now it makes sense. Even though it’s counterintuitive, it makes me want to learn more.”* Similarly to Justin and Morgan, encountering QM ideas that contradicted Jamie’s expectations heightened her interest and inspired a desire for further exploration.

August described a similar source of interest, with their response highlighting how an accessible metaphor could make a counterintuitive idea engaging. They especially enjoyed hearing a metaphor for the quantum eraser: “*When [the instructor] is explaining for spin one-half systems, like putting particles through subsequent analyzers. She was explaining the sock metaphor. You put a bundle of black socks, white socks, tall socks, short socks, through the first analyzer, and you get all of the tall socks. You put it through the second analyzer, and now you have all of the tall black socks. But through the third analyzer, now you have white socks again. And I was like, this is fun.*” In this case, the appeal seemed to come both from the surprising result itself and from the metaphor.

Taken together, these examples suggest that students were intrigued by counterintuitive quantum phenomena that contradict classical expectations, both when they encountered these phenomena on their own as well as during class. In particular, they were especially interested when those phenomena were presented through experiments or accessible representations.

## B. When course material feels unintuitive, physical representations can support students’ QM interest

While counterintuitive phenomena often contributed to students’ interest, students found it harder to be interested when they could not connect course material to a clear physical picture, especially in situations where QM felt unintuitive to them. For these students, course content did not always feel meaningfully grounded in physical understanding, leaving avenues for cultivating interest underdeveloped.

For example, Vanessa indicated that while she found QM overall interesting, she was less interested in topics that did not feel physically grounded to her, explaining: “*I'm not even sure if [the coursework] is currently grounded…I think it's making it so the work we're doing with it, I'm less interested in.*” For her, this lack of grounding was tied to difficulty forming a physical image of the QM formalism: “*I don’t know the image, but I can just do the math.”* She also described her understanding of QM as lacking intuition, saying “*I don’t feel like I have an intuitive understanding of what’s going on.”* For Vanessa, her lack of grounding appeared to constrain the development of her interest: *“I think I am interested in [QM]… I feel like I could be more interested in it. But I don’t feel… like, I’m…able to be more interested in it.”* Vanessa’s experience suggests that a lack of intuitive understanding in QM may hinder interest when students struggle to ground the mathematics in a physical image or context. Other students, too, echoed the sentiment that QM could feel unintuitive and lack a physical image.

For Danielle, QM felt unintuitive because she lacked expectations for what should physically happen in a given problem and for what answers might make sense. She directly contrasted this with her experience in previous classes, explaining, “*I don't really have a physical understanding of what's happening…In other classes, I can kind of understand what's happening, I can expect an outcome, and then that can kind of guide where my math should go. Whereas here… I don't think, like, what's physically supposed to happen, or what physical answer I should give*.” Here, her lack of intuition was tied to difficulty forming a physical picture that could guide her expectations, which made the material feel less grounded and left her feeling *“more unsteady.”* In one instance where Danielle could connect course content to a physical representation, she found the material more interesting: *"The Stern-Gerlach experiment was interesting. Just because that was a physical representation of what's happening.”* Another student, Justin, described a similar experience with the Stern-Gerlach experiment, which he found interesting because *“we were actually looking at what happens in the physics experiment.”* These examples suggest that physical representations can support interest by helping students form a clearer sense of what the formalism describes when the course material otherwise feels unintuitive.

Morgan similarly found that the math in QM “*isn’t as intuitive”* as in classical physics. However, her prior experience with QM experiments through a quantum summer camp helped guide her intuition during otherwise unintuitive calculations. Reflecting on that experience, she said, *“everything feels more intuitive, because I've seen the experiments, and can think about those experiments when we're doing these calculations.”* For this student, experience with experiment helped her connect the formalism to physical situations. At times when she could not relate course content to those experiments, she struggled to stay interested and motivated: “*[when] the application of what we’re learning is not there…it makes it hard to want to keep learning.”* Morgan’s comments suggest that experiments and applications helped make QM formalism feel more intuitive by connecting it to experiments and physical systems; when such connections were absent, she struggled to stay engaged. Together, these examples suggest that when QM formalism or course content felt unintuitive or difficult to connect to physical meaning, students found the material less interesting or harder to engage with, whereas experiments, applications, and physical representations helped students build such connections and supported their interest.

## IV. DISCUSSION

This study examined the role of intuition in students’ interest in an introductory upper-division QM course. We build on the work of Corsiglia et al. by connecting their distinction between counterintuitive and unintuitive aspects of QM to students’ interest in QM, a relationship that remains underexplored in prior QM education research. In particular, we found that students often described counterintuitive aspects of QM as interesting and were driven to learn more when they encountered results or phenomena that contradicted their expectations. This finding is consistent with literature from psychology suggesting that people often find counterintuitive phenomena attention-grabbing, interesting, and memorable [53]. By contrast, we found that when QM concepts felt unintuitive and formalism was difficult to connect to physical images or physical meaning, students found it harder to sustain interest, while connections to applications or experiments helped support their interest by making abstract material feel more physically meaningful. Our results also contribute to broader research showing that students’ epistemological and affective experiences are closely entangled [49–51] by illustrating how students’ interest can be connected to their experiences of intuition in introductory QM.

Our findings further suggest that instructional design may support students’ interest by helping them connect abstract formalism to physical meaning. In particular, students often described course components involving physical representations, applications, and experiments as resources that made QM feel more meaningful or easier to engage with, which is aligned with prior work in other physics fields [54–56]. These findings point to the possibility that instructional design may support student interest in part by helping students develop more intuitive and physically meaningful ways of understanding QM, a relationship that should be examined more directly in future work.

## V. IMPLICATIONS AND FUTURE DIRECTIONS

These results have several implications for instructors teaching introductory QM classes. Counterintuitive, nonclassical results of QM experiments, such as the double-slit experiment or Stern-Gerlach experiment, may help engage students in the course, particularly if they have encountered these experiments before. It may also be beneficial to explicitly connect course content to experiments or to provide students with hands-on or simulation-based experiences, an approach supported by Borish and Lewandowski’s work on students’ reasoning with quantum experiments [57,58]. Discussing applications of course material that are relevant to students may also support interest. For example, introducing quantum computing or magnetic resonance imaging could help students understand the utility of seemingly abstract topics, such as spin. Prior work has shown that students’ interest is supported when they are encouraged to explore the physical meaning behind equations they are using and when they are exposed to real-world implications of course content [54,56]. Instructors could also consider using metaphors and tangible examples to connect QM formalism to experiments and physical meaning, while ensuring that these metaphors are clearly defined and carefully framed to avoid unintended interpretations [59]. In these ways, introductory QM courses may help students navigate the epistemological and affective challenges of QM, fostering the interest that many students bring to the class and supporting their engagement and continued participation in QM-related fields.

Future work could extend this study in several directions. First, future research could continue to explore epistemology-affect connections in upper-division physics, including constructs beyond interest and intuition. Second, because the students interviewed had completed only the first of four courses in the QM sequence, an important next step is to examine how students’ interest and intuition develop longitudinally as they encounter new topics, representations, and applications across the sequence. Several students described the introductory, spin-focused course as providing a mathematical foundation, while anticipating that later topics, such as wavefunctions and the particle-in-a-box system, would feel more physically meaningful or interesting. This suggests that students’ experiences of interest and intuition may continue to shift as they move through the curriculum. A third future direction is to directly examine how instructional design may shape students’ intuition and interest, including how active-learning strategies support students’ opportunities to connect QM ideas to experiments, applications, and physical meaning.

Finally, we note that the sample size of this study was relatively small, and because the students self-selected into the interview sample, we may not have interviewed a representative cross-section of the class. In particular, all students interviewed were high-performing, engaging frequently in class and scoring well in the course overall. Future work could employ additional methods of data collection, such as surveys or classroom observations, to gather data from a wider range of students. Additionally, similar work could be conducted in different institutional contexts and QM course designs, including spins-first and wavefunctions-first QM courses.

## ACKNOWLEDGMENTS

We thank the students who participated in this study. This work was supported in part by startup funds from Oregon State University and by the National Science Foundation under Award No. DUE-2539516.